# Enhancing initial impedance models for inversion using self-supervised seismic representations

Gen Li [a], Zhaoyun Zong [a*], Man Tang [a], Fubin Chen [a]

[a] *State Key Laboratory of Deep Oil and Gas, China University of Petroleum (East China), Qingdao 266580, China.*

[*]*Corresponding author: E-mail address: zongzhaoyun@upc.edu.cn (Z.Y. Zong).*

*Postal address: State Key Laboratory of Deep Oil and Gas, China University of Petroleum (East China), No.66 West Changjiang Road, Huangdao District, Qingdao 266580, China.*

# Enhancing initial impedance models for inversion using self-supervised seismic representations

## Abstract

Sparse well coverage limits the ability of initial impedance models to capture interwell variations. To incorporate complementary seismic information, we develop an initial model enhancement framework based on self-supervised seismic representations. Complex-frequency and waveform readouts from frozen encoders reveal high baseline decodability across four representations and better information retention by denoising feature distillation under additive white Gaussian noise. Structural relationships derived from this representation guide the spatial propagation of low-frequency well constraints to update the background. A decoder conditioned on this background uses waveform information from the representations to supplement local impedance variations. The decoder is trained using joint supervision of the enhanced initial model and its inversion result through a differentiable physics-based solver. The enhanced model supplies both initialization and persistent reference constraints. Experiments on Overthrust and data from a field survey assess the contributions of background updating, model enhancement, and physical inversion. On Overthrust, enhanced models improve two sparsity-constrained inversion schemes under baseline and noisy conditions. Across three independent field evaluation wells, mean low-frequency normalized root-mean-square error (NRMSE) decreases by 33.79% relative to the input low-frequency model. Mean inversion NRMSE decreases by 26.01% for iteratively reweighted least squares and 28.70% for the alternating direction method of multipliers, relative to the corresponding inversions using the input model. These results establish initial model enhancement as an effective link between self-supervised seismic representations and physics-based acoustic impedance inversion.

# 1 Introduction

Constructing reliable initial impedance models is an important step in seismic impedance inversion when seismic bandwidth and well-log coverage are limited (Sun and Liu, 2022; Jia et al., 2023). Although seismic data alone cannot readily determine the absolute impedance background (Oldenburg et al., 1983; Li et al., 2017), waveform variations and reflection structure contain information that can constrain impedance variations and their spatial distribution (Ray and Chopra, 2016). Seismic representations are features extracted from seismic records to describe waveform characteristics and spatial relationships (Wang et al., 2023). Combining these representations with well-log data and geological prior information may improve how initial models capture subsurface impedance variations. The value of studying seismic representations therefore extends beyond obtaining compact data representations to identifying which information supports initial model construction and how it can be translated into effective inversion constraints.

Self-supervised pretraining offers a new approach to learning seismic representations by deriving learning targets from the data themselves, enabling networks to learn features from large volumes of unlabeled data and transfer them to downstream tasks. Masked autoencoders learn contextual relationships by reconstructing masked portions of the input (He et al., 2022). Feature prediction methods, exemplified by data2vec, predict latent features from masked inputs using teacher representations of the complete input as learning targets (Baevski et al., 2022; Assran et al., 2023). In exploration seismology, Sheng et al. (2025) developed a seismic foundation model through large-scale self-supervised pretraining and demonstrated the transferability of its representations to interpretation, processing, and reflectivity estimation tasks. Sansal et al. (2025) extended large-scale masked pretraining to three-dimensional seismic data from multiple surveys and evaluated the resulting representations through salt interpretation across geological settings. Self-supervised representations have also been applied to impedance inversion and velocity model building. Dou and Li (2024) applied representations learned through three-dimensional masked reconstruction to impedance inversion. Li et al. (2025) combined masked pretraining with fine-tuning supervised by well logs to build subsurface velocity models using low-frequency velocity models and seismic imaging information. These studies demonstrate the potential of self-supervised representations for subsurface model building and provide a basis for investigating the geophysical information they contain and how that information can be used.

Beyond downstream task performance, attention has also turned to the information encoded in pretrained representations and how it is organized and used (Caron et al., 2021). In computer vision, Park et al. (2023) found that contrastive learning and masked image modeling produce different spatial-frequency preferences and distributions of local and global information, with their relative advantages varying across evaluation tasks. Using geometric probes and subspace interventions, Zhou et al. (2026) further showed that how readily geometric information can be decoded depends on its organization within the representation, the feature layer, and the readout method. Investigations of seismic representations have also begun to examine these internal characteristics. Zou et al. (2026) analyzed layerwise sparsity and feature activations to investigate information selectivity in pretrained representations of prestack seismic data. Recent studies have also used frozen-encoder probes, feature similarity, and analyses of spatially dense features to examine the accessibility of seismic information and its structural organization (Guo et al., 2026; Ordonez et al., 2026). These studies provide initial insight into seismic representations. For seismic impedance inversion, however, identifying which information can provide effective constraints, and how it can improve background trends and impedance detail, requires further investigation in the context of geophysical model construction and inversion.

Using seismic representations to construct initial impedance models involves two related questions. The first is how structural relationships encoded in the representations can guide the spatial propagation of sparse well constraints and improve how existing models capture background variations. The second is how waveform information encoded in the representations can provide impedance detail consistent with the low-frequency background. These questions concern, respectively, the spatial extension of information from known wells and the recovery of variations within the effective seismic bandwidth. Addressing them requires linking representation information to impedance models under well and geological constraints, identifying the roles of different types of information in model construction, and assessing their stability and value for subsequent inversion.

To address these questions, we investigate self-supervised seismic representations and develop a well-constrained method for enhancing initial impedance models. We first compare four types of representations learned through masked autoencoding (MAE), denoising masked autoencoding (DMAE), feature distillation (FD), and denoising feature distillation (DFD), using frequency-related probes and perturbation experiments to assess information decodability and stability. Structural relationships extracted from the representations of frozen encoders then guide the spatial propagation of low-frequency well constraints to construct a low-frequency model. A conditional decoder trained on labeled synthetic data decodes waveform information from the seismic representations under low-frequency background constraints, and its output is used to construct an enhanced initial model. Finally, experiments on synthetic and field data evaluate the contributions of background updating and impedance-detail enhancement, together with their effects on subsequent physics-based inversion, using consistent observations and solver settings within each comparison.

The main contributions are as follows:

1. We characterize the information decodable from self-supervised seismic representations and its retention under perturbations. Using consistent readout procedures and paired perturbation tests across four pretrained representations, we identify differences in the decodability and retention of frequency and waveform information, together with their support for structural orientation estimation.

2. We propose an initial impedance model enhancement method that combines structural guidance with low-frequency-conditioned decoding. Structural relationships derived from the representations guide the propagation of well constraints, while decoder training guided by a physics-based solver enables the recovery of local impedance variations. These components connect low-frequency background updating with initial model enhancement.

3. We demonstrate the value of initial model enhancement for inversion under different sparsity constraints. Comparisons at successive stages using synthetic and field data distinguish the contributions of background updating, local impedance variations, and physics-based inversion, establishing a link between improved initial models and gains in inversion accuracy.

## 2 Self-Supervised Seismic Representation Analysis and Initial Model Construction

We investigate self-supervised seismic representations through a framework that links information analysis, initial model enhancement, and inversion evaluation, as shown in Figure 1. Frequency-related readouts and perturbation experiments are first used to compare the information decodability and stability of different pretrained representations. The representations are then used to update the background and supplement impedance detail: structural relationships guide the spatial propagation of constraints from known wells to update the low-frequency background, while supervised learning combines seismic representations with the updated background to construct an enhanced initial model. Finally, physics-based inversion is performed using the same observed data and corresponding solver settings within each comparison to evaluate the contributions of background updating and detail enhancement, and to assess the value of representation information for impedance model construction and inversion.

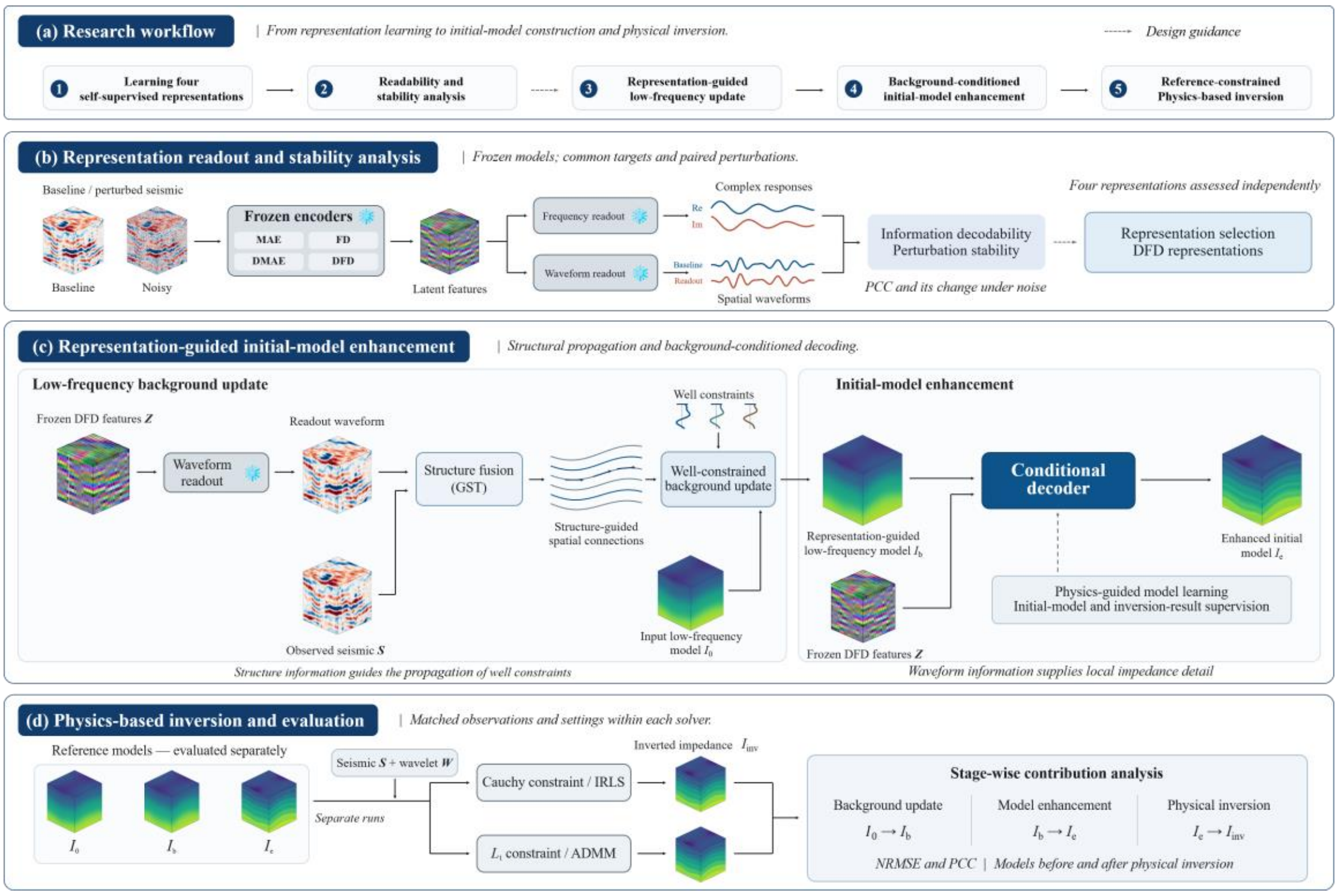

**Fig. 1.** Framework for representation-guided initial impedance model enhancement and inversion. (a) Overall workflow; (b) Representation readout and stability analysis; (c) Low-frequency background updating and initial model enhancement; (d) Physics-based inversion and contribution analysis.

## 2.1 Construction of Self-Supervised Seismic Representations

To identify seismic information that supports initial impedance model construction, we compare representations along two dimensions: learning objectives and input perturbations. Seismic amplitude reconstruction and teacher feature prediction are each paired with baseline or noisy inputs, yielding four types of representations: MAE, DMAE, FD, and DFD (Figure 2). Using a common encoder architecture, we compare information decodability and stability under perturbations across these learning schemes to guide representation selection for subsequent initial model construction.

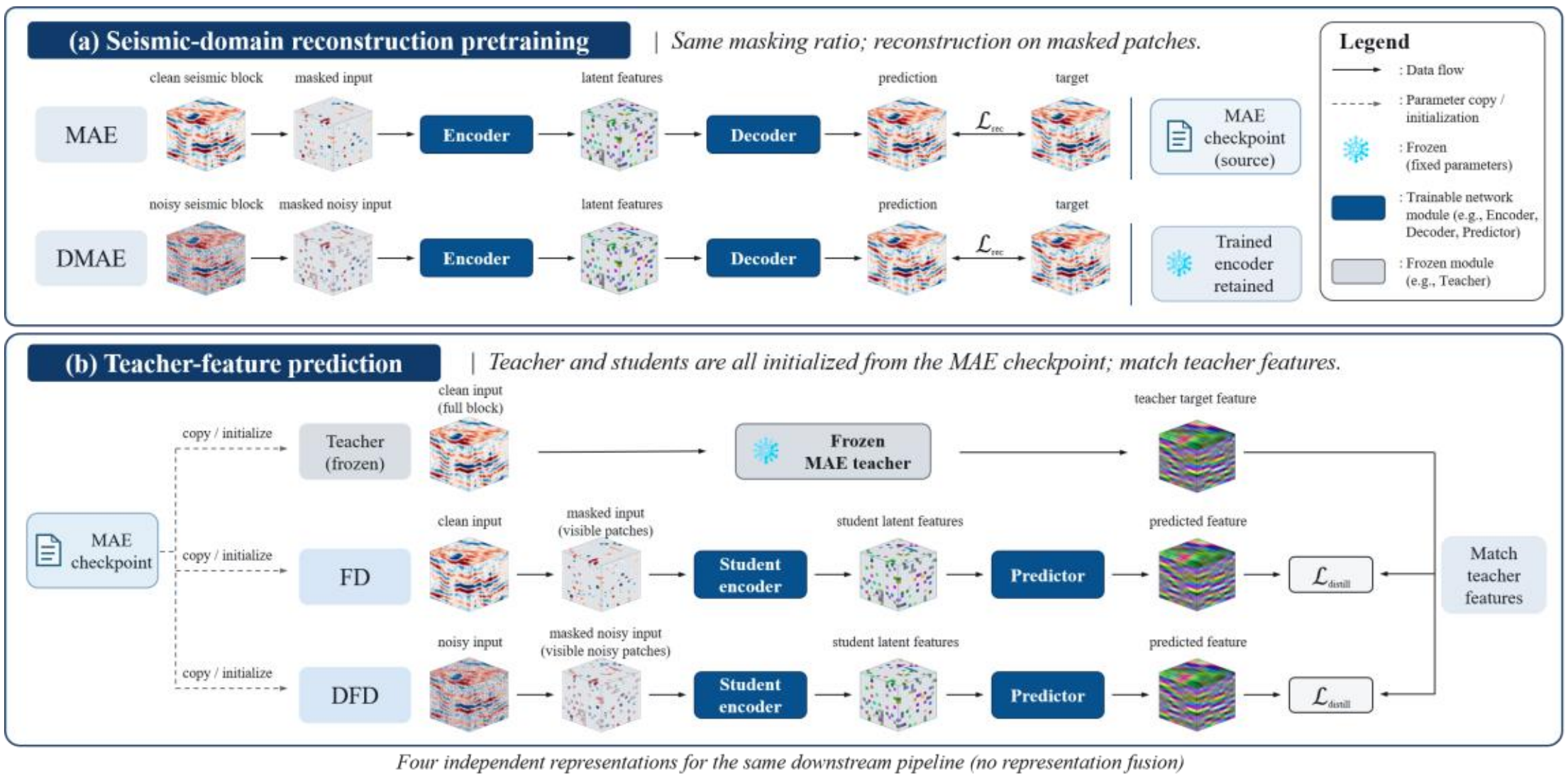

**Fig. 2.** Pretraining workflows for four types of self-supervised seismic representations. (a) Masked reconstruction and denoising reconstruction; (b) Feature distillation and denoising feature distillation using a frozen MAE encoder as the teacher.

Self-supervised pretraining used seismic data from 34 survey areas worldwide (U.S. Geological Survey, 2014; dGB Earth Sciences, 2023). Spatial resampling produced 268 three-dimensional volumes: 244 volumes from 31 areas formed the training set, while the remaining 24 volumes from three areas were held out. The training set contained 124,769 seismic blocks of size $120 \times 120 \times 120$. A fixed subset from one held-out area was used for validation and checkpoint selection. All four self-supervised tasks used the same data partition and derived their learning targets from the seismic data themselves.

Let $s$ denote an input seismic block and $E_\theta$ the encoder. The latent representation of the complete input is

$$Z = E_\theta(s), \qquad Z \in \mathbb{R}^{N \times d} \tag{1}$$

where $N$ is the number of patches and $d$ is the feature dimension. The encoder maps three-dimensional patches to feature vectors, adds positional encodings along the three axes, and uses a Transformer to model contextual relationships among patches. We use an eight-layer encoder with a feature dimension of 512. Each $120 \times 120 \times 120$ seismic block is partitioned into patches of $8 \times 8 \times 8$ samples, producing a $15 \times 15 \times 15$ latent feature grid. All four tasks use a random masking ratio of 80%; their inputs and prediction targets are summarized in Table 1.

**Table 1.** Training settings for four types of self-supervised seismic representations

| Pretraining method | Encoder input | Prediction target |
| --- | --- | --- |
| MAE | Visible patches of baseline seismic data | Baseline seismic amplitudes at masked positions |
| DMAE | Visible patches of noisy seismic data | Baseline seismic amplitudes at masked positions |
| FD | Visible patches of baseline seismic data | Teacher features from the complete baseline input |
| DFD | Visible patches of noisy seismic data | Teacher features from the complete baseline input |

MAE predicts masked seismic content from visible patches using an $L_1$ amplitude reconstruction loss evaluated at masked positions. DMAE adds noise to the input while retaining the same prediction targets and loss, training the network to recover baseline waveforms from perturbed observations (Vincent et al., 2008). Both tasks target amplitude recovery but differ in the input conditions presented to the encoder.

FD builds on MAE pretraining. The pretrained MAE encoder serves as a fixed teacher, and the student encoder is initialized from the same checkpoint. The teacher receives the complete baseline seismic input, whereas the student receives visible patches and uses a feature predictor to estimate teacher representations at masked positions. Training minimizes a Smooth $L_1$ feature loss after patchwise normalization, together with a feature alignment term at visible positions weighted by 0.1. The learning target thus shifts from seismic amplitudes to contextual representations of the complete input, with the teacher’s learned features providing the reference for student predictions.

DFD additionally perturbs the student input while keeping the teacher input and feature targets unchanged, aligning predictions from perturbed inputs with baseline teacher representations. Both DMAE and DFD use additive white Gaussian noise, with training signal-to-noise ratios randomly sampled between 0 and 20 dB. Baseline seismic data refer to inputs without additional simulated noise. These two tasks establish correspondence between perturbed observations and baseline targets in amplitude space and feature space, respectively, enabling comparison of information retention under different learning objectives.

After pretraining, each encoder is frozen and used to extract latent representations from complete seismic blocks for subsequent frequency information readout, structural relationship extraction, and impedance-detail prediction. All four representations share the same spatial grid and feature dimension, providing a consistent feature interface for readout evaluation and subsequent model enhancement.

## 2.2 Information readout and perturbation analysis of seismic representations

To assess the information available in self-supervised seismic representations, we define two tasks: complex-frequency response readout and waveform readout. These tasks evaluate the decodability of frequency-related information and the preservation of spatial waveform patterns, respectively. Both use learning targets derived from baseline seismic data and train linear readout heads to map frozen latent features to these targets:

$$q = Wh + b \tag{2}$$

where $h$ denotes the input latent features, $\hat{q}$ is the readout prediction, and $W$ and $b$ are trainable parameters. The complex-frequency readout targets the real and imaginary components of the baseline seismic responses, whereas the waveform readout targets the baseline seismic samples. The two heads are fitted separately using mean squared error with $L_2$ regularization. The encoders remain frozen, and only the readout parameters are optimized. For each task, all four representations use the same data partition and readout settings.

The readout heads are trained exclusively on baseline inputs. After training, the encoders and readout parameters remain fixed during paired evaluation of baseline seismic data and their noisy counterparts. All representations receive the same noise realizations, and predictions are always compared with targets derived from the baseline data using the Pearson correlation coefficient (PCC). Baseline performance indicates information decodability, whereas performance under noise and its change from the baseline indicate information retention.

Together, the two readout tasks link frequency information in the latent space to its expression in spatial waveforms, providing a basis for subsequent structural relationship extraction and initial model enhancement.

## 2.3 Low-frequency model construction guided by structural fusion of seismic data and representation readouts

To use decodable waveform information and its retention under perturbations for low-frequency model construction, we propose a background updating method guided by structural fusion of seismic data and representation readouts. First, waveform readout from frozen representations maps information encoded in feature channels onto the seismic sampling grid. Local structural orientations are then estimated from the original seismic data and readout waveforms to guide the spatial propagation of low-frequency constraints from known wells. Through these structural correspondences, latent information contributes to background updating, combining the representations’ information retention under perturbations with the structural detail captured by the original seismic data.

### 2.3.1 Waveform readout from frozen representations

A frozen encoder extracts latent features from overlapping seismic windows. After subtracting the corresponding zero-input responses, the features are assembled into a spatially contiguous patch-feature field through weighted stitching. Let $\hat{s}$ denote the readout waveform volume. For the $j$-th patch, an affine readout head maps the feature $z_j$ to the predicted waveform $\hat{s}_j$:

$$\hat{s}_j = W_r z_j + b_r \tag{3}$$

where $W_r$ and $b_r$ are the readout parameters. The readout matrix maps combinations of feature channels to the 512 sampling positions within each patch.

The readout parameters are fitted by ridge regression on synthetic seismic data, with the encoder kept frozen. Both the encoder and the readout head remain fixed during application. This process converts waveform information encoded in the latent space into a spatial representation on the original seismic sampling grid, allowing spatial derivatives to be used for local structural estimation.

### 2.3.2 Local structural estimation and orientation fusion

Updating the background model requires identifying spatial correspondences between wells and estimating local structural orientations. We use the gradient structure tensor (GST) as a common structural estimator for the original seismic data and readout waveforms. The GST characterizes reflection structure through local gradient statistics: the eigenvector associated with the largest eigenvalue gives the normal to the local reflector, while relative differences among the eigenvalues indicate the dominance of this orientation (Fehmers and Höcker, 2003). These quantities are used to establish structural correspondences and determine orientation fusion weights, translating waveform geometry into constraints on background updating. Wu (2017) incorporated structure-tensor-derived orientations into inversion regularization to extend well-log constraints along seismic structures and recover subsurface models consistent with reflection geometry. Following this principle, we use GST to extract local structural information from the original seismic data and representation readout waveforms, and fuse the resulting orientations according to their directional dominance and mutual consistency. The fused orientations provide spatial correspondences for updating the interwell background.

We construct the GST separately for the original seismic data $s$ and the readout waveform $\hat{s}$:

$$J_u = G_\sigma * \left( \nabla u \nabla u^{\mathsf{T}} \right), \qquad u \in \{s, \hat{s}\} \tag{4}$$

where $G_\sigma$ is a Gaussian smoothing kernel and $\nabla u = (u_x, u_y, u_t)^T$. Let the eigenvalues satisfy $\lambda_{u,1} \geq \lambda_{u,2} \geq \lambda_{u,3}$. The unit eigenvector $n_u$ associated with the largest eigenvalue estimates the local reflector normal. The temporal slopes in the two lateral directions and the structural directionality measure are defined as

$$p_u = \begin{bmatrix} -n_{u,x} / n_{u,t} \\ -n_{u,y} / n_{u,t} \end{bmatrix}, \qquad q_u = \frac{\lambda_{u,1} - \lambda_{u,2}}{\max(\lambda_{u,1}, \varepsilon)} \tag{5}$$

Here, $q_u$ measures the dominance of the local orientation and serves as a reliability weight for orientation fusion. Weights are set to zero at locations with low energy or degenerate orientations.

To incorporate structural information from the representations into seismic orientation estimation, we define weights based on the reliability and agreement of the two orientation estimates:

$$w_{\hat{s}} = q_{\hat{s}}, \qquad w_s = q_s \left[ \gamma + (1-\gamma) \left( n_s^T n_{\hat{s}} \right)^2 \right] \tag{6}$$

The fused slope vector is

$$p = \frac{w_s p_s + w_{\hat{s}} p_{\hat{s}} + \varepsilon_p p_0}{w_s + w_{\hat{s}} + \varepsilon_p} \tag{7}$$

The parameter $\gamma$ controls the weight retained by the original seismic branch when the two orientations disagree. The squared inner product removes the sign ambiguity of the normal vectors. The parameter $\varepsilon_p$ provides numerical stabilization, and $p_0$ takes the readout slope vector when valid and zero otherwise. When the readout orientation is invalid, the consistency-based attenuation of the original seismic weight is disabled.

Through this fusion, the readout waveform provides a separate structural orientation estimate and modulates the weight assigned to the original seismic orientation, allowing latent information to directly guide interwell low-frequency model construction.

### 2.3.3 Background updating under well constraints

Using the fused slopes $p$, we establish temporal correspondences between laterally adjacent locations on the model node grid and construct a directional difference operator $D_p$. This operator measures model differences between structurally corresponding locations, translating geometric information from the original seismic data and representation readouts into spatial constraints for updating the interwell background.

Structure-guided interpolation uses seismic structural information to constrain spatial continuity while honoring known well-log values (Hale, 2009; Niu et al., 2018). Propagating well-log properties along stratigraphic correspondences also provides a basis for constructing low-frequency models for impedance inversion (Bi et al., 2022). Building on these principles, we incorporate the representation-assisted structural correspondences into a background update constrained by the existing model and well-log data.

Let $I_0$ denote the input low-frequency model, whose values at the conditioning wells match the corresponding low-frequency well logs, and let $m_0 = logI_0$. The log-impedance update $r$ is obtained by solving the following optimization problem while keeping the values at the conditioning wells fixed:

$$r^* = \underset{r:r|_{\Omega_w}=0}{\arg\min} \left[ \| r \|_2^2 + \lambda_s \left\| W_p^{1/2} D_p (m_0 + r) \right\|_2^2 + \lambda_t r^T T r \right] \tag{8}$$

Here, $\Omega_w$ denotes the known well constraint locations; $W_p$ is the structural connection weight matrix determined by node distances and graph normalization; $T$ is the temporal smoothing penalty matrix; and $\lambda_s$ and $\lambda_t$ control the strengths of the structural and temporal smoothing constraints, respectively. The first term limits departure from the existing background, the second promotes continuity of the updated model along structural correspondences, and the third controls temporal variations in the update. The well constraints preserve low-frequency information from the logs, while the structural relationships inferred with the aid of the representations guide adjustments to the interwell model.

The solution is expressed as a smooth log-impedance update field $\tilde{r}$ and converted to a physical impedance increment. To concentrate the adjustment in the low-frequency background, we apply a 10 Hz low-pass filter to this increment and taper it near the time-window endpoints to obtain the updated background:

$$I_b = I_0 + \omega(t) \mathcal{L}_{10} \left[ I_0 \left( \exp(\tilde{r}) - 1 \right) \right] \tag{9}$$

where $\mathcal{L}_{10}$ is the 10 Hz low-pass operator and $\omega(t)$ is the endpoint taper. Values at known well locations and constrained boundaries remain unchanged during updating.

Through waveform readout and structural fusion, this method converts structural information encoded in the latent space into directional constraints on background updating. Well logs and the existing model provide the impedance background reference, while the fused structural relationships guide its spatial adjustment between wells. The resulting $I_b$ supplies the background for subsequent initial model enhancement, connecting the use of representation information in low-frequency model refinement and initial model construction.

## 2.4 Physics-guided representation decoding for initial model enhancement

The preceding background update uses structural information in the representations to adjust the interwell distribution of low-frequency impedance. We further decode these representations under low-frequency background constraints to construct an initial model that captures local impedance variations. To connect representation decoding with subsequent inversion, we incorporate a differentiable physics-based solver into training and jointly supervise the network-generated initial model and the corresponding inversion result. This joint supervision guides the decoder to enhance initial models for subsequent physics-based inversion.

### 2.4.1 Representation decoding and initial model construction with low-frequency conditioning

Previous studies have shown that combining background models with seismic data as network inputs can provide prior constraints for impedance modeling (Zhang et al., 2021; Song et al., 2022; Sun et al., 2024). Here, we represent the seismic data using features extracted by a frozen pretrained encoder and construct the initial model through a decoder conditioned on the low-frequency background:

$$I_e = \mathcal{N}_{\phi}\left(E_{\theta}(s), I_b\right) \tag{10}$$

where $s$ is the input seismic data, $E_{\theta}$ is the pretrained encoder, and $I_b$ is the input low-frequency background. The operator $\mathcal{N}_{\phi}$ encompasses conditional decoding and impedance-scale restoration, $\phi$ denotes the trainable decoder parameters, and $I_e$ is the initial impedance model constructed by the network.

The low-frequency background participates in feature fusion and provides an impedance reference for model construction. The decoder extracts information related to impedance variations from the seismic representations, supplementing local variations not fully captured by the background. The network uses a relative half-log impedance parameterization referenced to the background and restores the absolute impedance scale from the input background. In this way, background constraints and representation information jointly contribute to initial model construction.

During training, the pretrained encoder remains frozen, and only the decoder parameters are optimized. This enables the decoder to use information contained in the fixed representations to enhance the initial model under low-frequency background constraints.

### 2.4.2 Initial model learning guided by differentiable inversion

Learning-based inverse methods have coupled networks with physical forward operators and iterative reconstruction (Adler and Öktem, 2018). In seismic inversion, convolutional consistency has been combined with impedance-label supervision (Zhao et al., 2023), and inversion-model errors have been used to train a neural misfit function (Sun and Alkhalifah, 2022). Here, the initial-model decoder is trained through a fixed differentiable inversion operator.

The initial model enhancement network is trained using 200 three-dimensional synthetic impedance models generated with an extended version of the open-source cigChannel modeling code (Wang et al., 2025), with 180 models used for training and 20 for validation. Randomized stratigraphic and structural parameters produce different impedance distributions. Synthetic seismic data are generated by convolving impedance-derived reflection coefficients with randomized wavelets, and the 10 Hz low-frequency component of each impedance model provides the background condition. During training, the pretrained encoder remains frozen, and only the conditional decoder is optimized. The network-generated initial model serves as both the initialization and the model reference in a differentiable time-domain solver:

$$I_{\mathrm{T}} = \mathcal{T}_6\left(I_e; s, w\right) \tag{11}$$

where $w$ is the wavelet, $\mathcal{T}_6$ denotes six iterations of iteratively reweighted least squares (IRLS), and $I_T$ is the resulting inverted impedance model. The solver formulation is given in Section 2.5.

The synthetic impedance ground truth $I^*$ supervises both the inversion result and the initial model:

$$\mathcal{L}_{train} = \ell(I_T, I^*) + \lambda_r \ell(I_e, I^*) \tag{12}$$

where $\lambda_r$ controls the auxiliary supervision of the initial model. The first term propagates the inversion error through the differentiable solver to the decoder, guiding it to construct initial models suited to subsequent inversion. The second directly constrains the impedance levels and local variations of the initial model through ground-truth supervision, maintaining a suitable starting point for the physics-based inversion.

Both supervision terms use a combined amplitude and temporal-difference loss:

$$\ell(P,T) = \frac{1}{N}\sum_{i=1}^{N} \rho_\beta\left(\frac{P_i - T_i}{a}\right) + \frac{\lambda_{\mathrm{g}}}{M}\sum_{j=1}^{M}\left|\frac{\Delta_t P_j - \Delta_t T_j}{a}\right| \tag{13}$$

where $P$ and $T$ denote the predicted and target impedance, respectively, and $a$ is the normalization scale. The function $\rho_\beta$ is the pointwise Smooth L1 penalty, with $\beta$ specifying the transition between quadratic and linear penalties; $\lambda_g$ weights the temporal-difference term. Here, $N$ is the total number of supervised samples, and $M$ is the total number of supervised pairs of adjacent time samples within individual traces. The indices $i$ and $j$ refer to samples and sample pairs, respectively, while $\Delta_t P_j$ and $\Delta_t T_j$ denote the predicted and target impedance differences across the $j$-th pair. The two terms measure the mean discrepancies in impedance amplitude and local variation, respectively.

We set $\beta = 0.1$, $\lambda_g = 0.2$ and $\lambda_r = 0.2$. During training, the encoder and physics-based solver parameters remain fixed, and only the decoder is optimized through joint supervision.

After training, the network decodes seismic representations under the updated background conditions to capture impedance variations in the initial model. The resulting enhanced initial model combines the low-frequency background reference with supplementary information from the representations, providing both the initialization and the reference constraint for subsequent physics-based inversion.

## 2.5 Physics-based inversion and evaluation using enhanced initial models

The preceding method uses structural relationships in seismic representations to guide the spatial propagation of well constraints and incorporates waveform information to supplement local impedance variations, producing an enhanced initial model. We use this model as both the initialization and the reference constraint for impedance inversion, combining seismic data fitting with sparse regularization of the reflection coefficients.

We employ IRLS to solve the inversion problem with a Cauchy sparsity penalty and the alternating direction method of multipliers (ADMM) to solve the problem with an $L_1$ sparsity penalty. The IRLS formulation matches the differentiable solver used during training, linking initial model learning with subsequent inversion (Sacchi, 1997). ADMM handles the nonsmooth $L_1$ term through variable splitting, providing an alternative inversion scheme (Boyd et al., 2011). Both schemes use the same forward model and reference-model constraint to evaluate the contribution of initial model enhancement to impedance inversion under different sparsity penalties.

### 2.5.1 Forward model and reference-model constraint

Let $I_{ref}$ denote the model used to initialize and constrain the inversion. In the comparison experiments, $I_{ref}$ is set to the input low-frequency model $I_0$, the representation-guided low-frequency model $I_b$, or the enhanced initial model $I_e$. For a seismic trace containing $N$ samples, we use the first-sample impedance of $I_{ref}$ as the absolute scale and define the relative half-log impedance as

$$m(t) = \frac{1}{2} \log \frac{I(t)}{I_{\text{ref}}(t_0)}, \qquad m_{\text{ref}}(t) = \frac{1}{2} \log \frac{I_{\text{ref}}(t)}{I_{\text{ref}}(t_0)} \tag{14}$$

where $t_0$ is the start of the time window. During inversion, we enforce $m(t_0) = 0$, fixing the first-sample impedance to the reference value.

When impedance contrasts between adjacent samples are small, the reflection coefficients can be approximated by first-order differences of the half-log impedance:

$$r \approx Dm, \qquad s = WDm + \epsilon \tag{15}$$

where $r$ is the reflectivity vector, $s$ is the observed seismic trace, $D$ is the temporal difference operator, and $W$ is the wavelet convolution matrix. The term $\epsilon$ accounts for observational noise and forward-model approximation errors.

Combining seismic data fitting, the reference-model constraint, and a sparsity penalty on the reflection coefficients gives the inversion objective:

$$\min_{m:m(t_0)=0}\left[\frac{\| WDm-s\|_2^2}{2\| W\|_F^2}+\frac{\lambda}{2N}\| m-m_{ref}\|_2^2+\frac{\mu}{N-1}\sum_{i=1}^{N-1}\Phi\left((Dm)_i\right)\right] \tag{16}$$

Here, $\lambda$ and $\mu$ control the strengths of the reference-model and sparsity constraints, respectively; $\Phi$ is the reflection-coefficient penalty function, and $\|\ \|_F$ denotes the Frobenius norm. The first term measures seismic data misfit, the second penalizes departures from the reference model, and the third promotes sparse reflection coefficients. Normalizing the data term by the squared Frobenius norm of the convolution matrix preserves the relative weighting of the objective terms when the seismic data and wavelet amplitudes are scaled by the same factor.

The reference model remains fixed throughout the iterations, providing the initial state, the absolute impedance scale, and a persistent model constraint. Thus, when $I_e$ is used as the reference, the background and local impedance variations incorporated through representation-assisted enhancement contribute to subsequent impedance recovery.

### 2.5.2 Two sparsity-constrained inversion schemes

Cauchy regularization and IRLS. We constrain the reflection coefficients using the Cauchy penalty:

$$\Phi_{\mathrm{C}}(r)=\frac{1}{2}\log\left[1+\left(\frac{r}{c}\right)^2\right] \tag{17}$$

where $r$ denotes an individual reflection coefficient and $c$ is the penalty scale parameter. Starting from $m_{ref}$, IRLS updates the quadratic penalty weights using the current reflectivity $Dm$ and then solves the resulting linear system containing the seismic data-fitting, reference-model, and weighted sparsity terms. We perform six iterations, consistent with the differentiable solver in Section 2.4, so that initial model learning and subsequent inversion use the same solution procedure.

$L_1$ regularization and ADMM. The alternative inversion scheme uses the $L_1$ penalty:

$$\Phi_1(r) = |r| \tag{18}$$

ADMM uses variable splitting to separate the quadratic model update from the treatment of the nonsmooth sparsity term. After introducing the split variable $z = Dm$, the algorithm alternates between solving for the impedance model, applying soft thresholding to the reflectivity variable, and updating the dual variable. These steps jointly account for seismic data fitting, the reference-model constraint, and reflectivity sparsity. The model is initialized with $m_{ref}$, and 200 iterations are performed.

The two schemes use the established IRLS and ADMM algorithms to solve the Cauchy- and $L_1$-regularized inversion problems, respectively. Within each scheme, different reference models are evaluated using the same observed seismic data, wavelet, solver parameters, and iteration count. Inversion is performed trace by trace over the full target time window. The absolute impedance scale is then restored using the first-sample impedance of the reference model:

$$I_{\text{inv}}(t) = I_{\text{ref}}(t_0)\exp\left[2m_{\text{inv}}(t)\right] \tag{19}$$

where $m_{inv}$ is the inverted relative half-log impedance and $I_{inv}$ is the final inversion result.

## 2.6 Evaluation metrics and aggregation

We use the normalized root-mean-square error (NRMSE) and Pearson correlation coefficient (PCC) to evaluate numerical error and agreement in variation patterns, respectively. Let $P_i$ and $T_i$ denote the evaluated and target values at the $i$-th sample, and let $N$ be the number of evaluation samples. The metrics are defined as

$$\text{NRMSE} = \frac{100\%}{A}\sqrt{\frac{1}{N}\sum_{i=1}^{N}(P_i - T_i)^2} \tag{20}$$

$$\text{PCC} = \frac{\sum_{i=1}^{N}(P_i - \bar{P})(T_i - \bar{T})}{\sqrt{\sum_{i=1}^{N}(P_i - \bar{P})^2\sum_{i=1}^{N}(T_i - \bar{T})^2}} \tag{21}$$

where $A$ is the normalization scale, and $\bar{P}$ and $\bar{T}$ are the respective sample means. NRMSE is expressed as a percentage, with lower values indicating smaller model errors. PCC values closer to 1 indicate greater agreement between the variation patterns of the evaluated results and targets.

For the Overthrust experiments, the range of the true impedance values provides the common normalization scale. For the field data, the scale is the mean impedance of the corresponding evaluation target at each well. Within each experiment, all methods use the same target frequency band, evaluation domain, and normalization scale.

For complex-frequency response readout, PCC is calculated separately for the real and imaginary components of each frequency–decay combination and then averaged with equal weights across the respective combinations. For waveform readout, PCC is calculated by pooling all valid waveform samples.

# 3 Experiments and results

This section examines the information encoded in self-supervised seismic representations and its value for impedance modeling. We first compare information decodability and retention under perturbations across the four types of representations using complex-frequency response readout, waveform readout, and structural orientation assessment. These comparisons inform the subsequent selection of representations and use of structural information. We then evaluate background updating through structural fusion and initial model enhancement through representation decoding on the Overthrust model, assessing the contribution of each stage to impedance inversion. Finally, field data are used to evaluate the workflow with observed seismic data and well-log constraints.

## 3.1 Analysis of latent representations

To identify the information that self-supervised seismic representations can contribute to initial model construction, we compare MAE, FD, DMAE, and DFD representations in terms of complex-frequency information decodability, waveform retention, and structural orientation consistency. The complex-frequency readout heads are fitted using the seismic training data from self-supervised pretraining, with checkpoints selected on held-out data. The waveform readout heads are fitted and their regularization parameters selected using independent synthetic seismic data. The trained heads are applied directly to Overthrust and the field data, with both encoder and readout parameters fixed throughout evaluation. Readouts under baseline, 10 dB, and 0 dB conditions are compared against the same baseline targets. All representations use the same additive white Gaussian noise realization for each dataset and noise level. For the field data, the baseline is the original seismic record without added simulated noise.

We first assess frequency-related information through a complex-frequency response prediction task. Local lateral averaging is applied to the baseline seismic data, and finite-window complex-frequency responses are calculated from the resulting traces at different frequency–decay combinations. Their real and imaginary components serve as targets for training the complex-frequency readout head. Target construction and prediction from latent features are expressed as

$$Q = \mathcal{C}(s_0), \qquad \hat{Q}^{(\nu)} = \mathcal{D}_{\mathrm{C}}\left(E_\theta(s_\nu)\right) \tag{22}$$

where $s_0$ denotes the baseline seismic data and $s_\nu$ denotes the input under the corresponding evaluation condition. Here, $\mathcal{C}$ computes the complex-frequency responses, $E_\theta$ is the frozen encoder, and $\mathcal{D}_C$ is the readout head trained following Section 2.2. For each frequency–decay combination, predictions and targets are pooled across evaluation samples to calculate PCC separately for the real and imaginary components. These correlations are then averaged with equal weights across combinations:

$$\bar{\rho}_c = \frac{1}{|\mathcal{Q}_c|} \sum_{q \in \mathcal{Q}_c} PCC\left(Q_{q,c}, Q_{q,c}\right), \qquad c \in \{R, I\} \tag{23}$$

where $\mathcal{Q}_c$ denotes the set of combinations evaluated for component $c$. Table 2 summarizes the results under baseline, 10 dB, and 0 dB conditions.

**Table 2.** Complex-frequency response readout PCC under different noise conditions. Each entry reports the real/imaginary components.

| Representation | Overthrust | | | Field | | |
| --- | --- | --- | --- | --- | --- | --- |
| | Baseline | 10 dB | 0 dB | Original | 10 dB | 0 dB |
| MAE | **0.9915 / 0.9749** | 0.9656 / 0.9288 | 0.8767 / 0.8119 | **0.9934 / 0.9820** | 0.9448 / 0.8757 | 0.8421 / 0.7462 |

| Representation | Overthrust | | | Field | | |
|---|---|---|---|---|---|---|
| | Baseline | 10 dB | 0 dB | Original | 10 dB | 0 dB |
| FD | 0.9894 / 0.9736 | 0.9673 / 0.9354 | 0.9023 / 0.8582 | 0.9917 / 0.9795 | 0.9587 / 0.9020 | 0.8838 / 0.7996 |
| DMAE | 0.9888 / 0.9698 | 0.9820 / 0.9599 | 0.9606 / 0.9351 | 0.9919 / 0.9796 | 0.9793 / 0.9496 | 0.9393 / 0.8884 |
| DFD | 0.9885 / 0.9703 | **0.9855 / 0.9659** | **0.9817 / 0.9595** | 0.9916 / 0.9790 | **0.9845 / 0.9588** | **0.9711 / 0.9208** |

All four representations exhibit high complex-frequency information decodability under baseline conditions. Across the two datasets, PCC ranges from 0.9885 to 0.9934 for the real components and from 0.9698 to 0.9820 for the imaginary components. MAE achieves the highest baseline correlations, whereas DFD achieves the highest correlations for both components at 10 dB and 0 dB. On Overthrust at 0 dB, DFD retains real/imaginary PCC values of 0.9817 / 0.9595, corresponding to decreases of 0.0067 and 0.0108 from baseline. The corresponding decreases for MAE are 0.1147 and 0.1631. The field data show the same advantage in information retention, with DFD maintaining PCC values of 0.9711 / 0.9208 at 0 dB. Thus, although all four representations retain readily decodable frequency-related information, DFD better preserves this information under input perturbations. Figure 3 illustrates how the real- and imaginary-component readout correlations change with noise level across the four representations on both datasets.

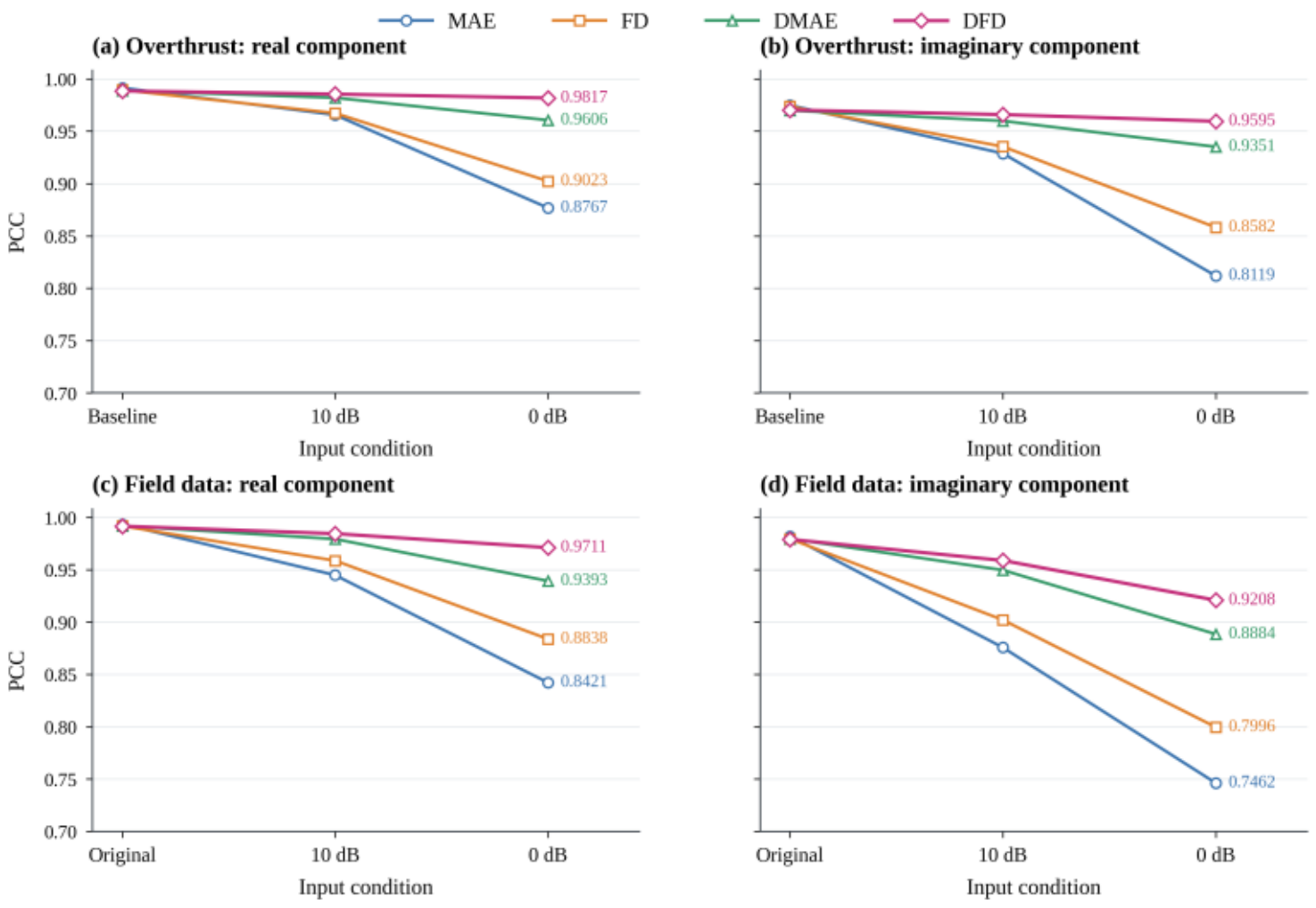

**Fig. 3.** Complex-frequency readout PCC under different noise conditions. (a) (b) Real and imaginary components on Overthrust, respectively; (c), (d) corresponding

components for the field data.

A separate waveform readout head, trained to predict the baseline seismic samples within each patch, maps the frozen latent features to spatial waveforms. This task tests whether the information retention observed in the complex-frequency readouts also extends to waveform shape. Using the baseline seismic data $s_0$ as the fixed reference, we pool valid waveform samples to calculate PCC and its decrease from the baseline condition:

$$\rho_{\mathrm{W}}^{(v)} = \mathrm{PCC}\left(\hat{s}^{(v)}, s_0\right), \qquad \Delta\rho_{\mathrm{W}}^{(v)} = \rho_{\mathrm{W}}^{(\mathrm{base})} - \rho_{\mathrm{W}}^{(v)} \tag{24}$$

where $\hat{s}^{(v)}$ is the waveform readout under input condition $v$. A higher PCC and a smaller decrease indicate better preservation of waveform shape under perturbations. Table 3 uses the same Overthrust and field input volumes as the complex-frequency evaluation.

**Table 3.** Waveform readout PCC on Overthrust and the field data

| Representation | Overthrust | | | Field | | |
|---|---|---|---|---|---|---|
| | Baseline | 10 dB | 0 dB | Original | 10 dB | 0 dB |
| MAE | 0.9720 | 0.8765 | 0.7260 | **0.9630** | 0.8200 | 0.6776 |
| FD | **0.9737** | 0.9223 | 0.8118 | 0.9592 | 0.8812 | 0.7353 |
| DMAE | 0.9675 | 0.9441 | 0.8834 | 0.9504 | 0.9153 | 0.8257 |
| DFD | 0.9735 | **0.9639** | **0.9406** | 0.9608 | **0.9422** | **0.8924** |

Under baseline conditions, waveform PCC ranges from 0.9675 to 0.9737 on Overthrust and from 0.9504 to 0.9630 on the field data, indicating that all four representations retain the principal waveform variations. With added noise, DFD maintains the highest PCC on both datasets. On Overthrust at 0 dB, its waveform PCC is 0.9406, a decrease of 0.0330 from baseline, compared with decreases of 0.0841, 0.1619, and 0.2460 for DMAE, FD, and MAE, respectively. On the field data, DFD achieves a PCC of 0.8924 at 0 dB, with the smallest decrease of 0.0684. The information retention observed in the complex-frequency evaluation therefore also appears as preservation of spatial waveform shape, providing a waveform expression suitable for subsequent reflection-structure estimation.

To examine whether waveform preservation supports structural estimation, we extract structural normals from the input seismic data and each waveform readout using identical GST parameters. Taking the unit normals $n_{0,i}$ estimated from the baseline seismic data as the reference, we calculate the mean unsigned angular difference:

$$\bar{\theta}^{(v)} = \frac{180}{\pi\,|\Omega|} \sum_{i \in \Omega} \arccos \left| \left( n_i^{(v)} \right)^T n_{0,i} \right| \tag{25}$$

where $\Omega$ is the common set of evaluation locations determined from the baseline seismic data, and $n_i^{(v)}$ is the unit structural normal under the corresponding input condition. The absolute inner product removes the sign ambiguity of the normals; smaller angles indicate closer agreement with the baseline structure. For the field data, the reference normals are estimated from the original recorded seismic data. The results are presented in Table 4.

**Table 4.** Mean angular differences relative to the GST orientations estimated from the baseline seismic data (°).

| Structural information source | Overthrust | | | Field | | |
| --- | --- | --- | --- | --- | --- | --- |
| | Baseline | 10 dB | 0 dB | Original | 10 dB | 0 dB |
| Input seismic | 0.00 | 9.78 | 25.39 | 0.00 | 12.58 | 34.46 |
| MAE readout | 4.75 | 22.32 | 47.14 | 8.82 | 36.93 | 49.99 |
| FD readout | 3.79 | 11.89 | 26.82 | 11.63 | 33.40 | 50.76 |
| DMAE readout | 4.51 | 8.17 | 14.42 | 20.95 | 10.43 | 22.53 |
| DFD readout | 3.08 | 3.37 | 4.69 | 12.24 | 4.92 | 5.25 |

On Overthrust, the DFD readout yields mean angular differences of 3.08°, 3.37°, and 4.69° under baseline, 10 dB, and 0 dB conditions, respectively, lower than those of the other three representations in each condition. Relative to GST applied directly to the noisy seismic data, these angular differences are reduced by 65.54% at 10 dB and 81.52% at 0 dB. On the original field data, MAE yields the smallest angular difference among the four representations. With additional noise at 10 dB and 0 dB, DFD yields angular differences of 4.92° and 5.25°, respectively, smaller than those obtained from the input seismic data or the other representations. Together, the waveform correlations and GST angular differences show that DFD preserves waveform shape under the tested perturbations and supports structural estimates that remain consistent with the baseline observations. Figure 4 presents the waveform correlations and structural angular differences alongside representative waveform sections and local enlargements, relating the quantitative comparisons to the preservation of reflection events.

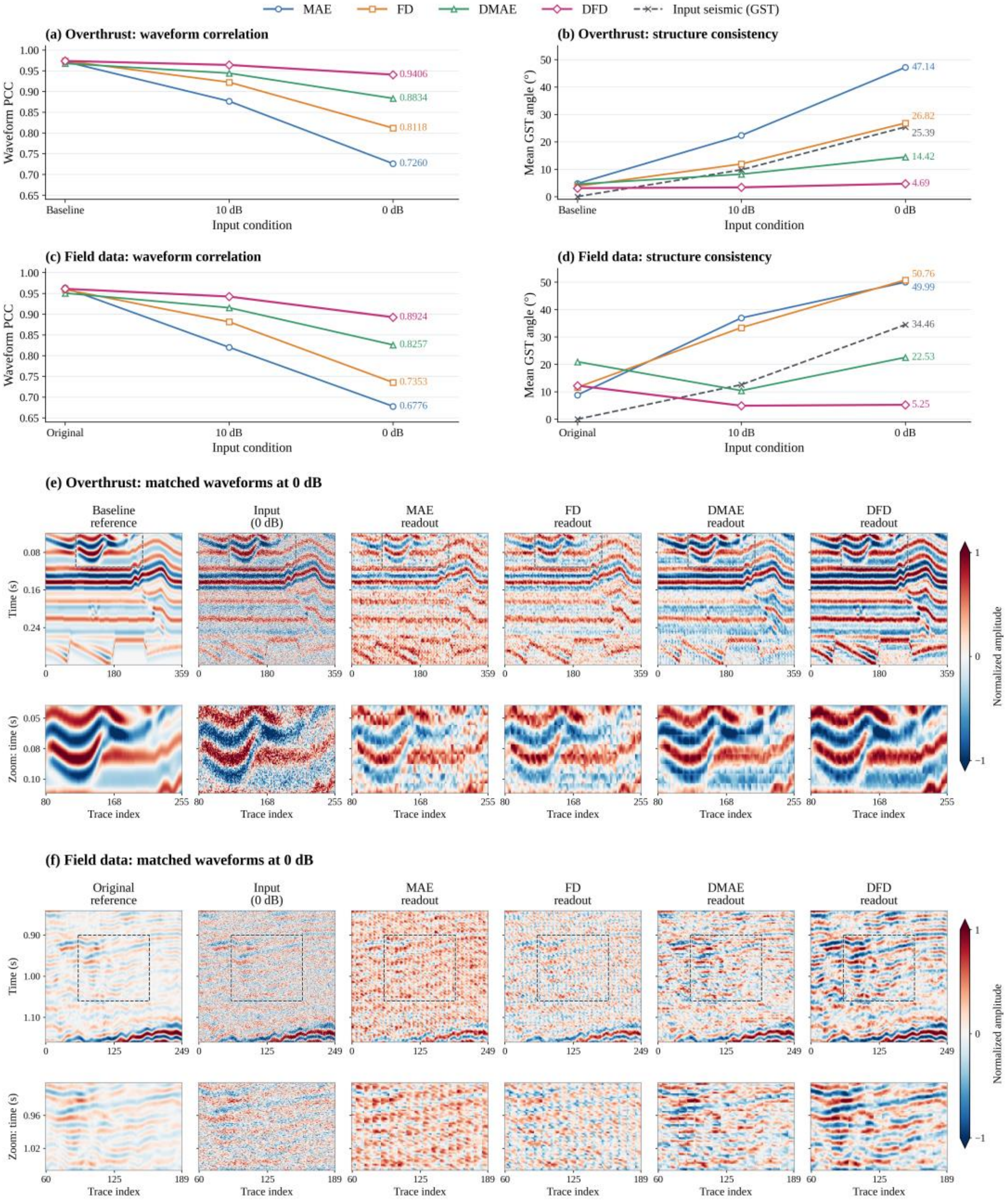

**Fig. 4.** Waveform preservation and structural orientation consistency under noise. (a), (b) Waveform PCC and mean GST angular differences on Overthrust, respectively; (c), (d) corresponding metrics for the field data; (e), (f) representative waveform sections and local enlargements at 0 dB for Overthrust and the field data, respectively. Dashed boxes indicate the regions enlarged below.

These results show that all four self-supervised representations retain frequency and waveform information with high baseline decodability, while DFD provides stronger information retention under observation perturbations. Its waveform readouts preserve high correlations and structural orientations consistent with the baseline observations, supporting their use in structure-guided modeling. DFD is therefore used in the subsequent modeling experiments: structural information from its waveform readouts is combined with that from the original seismic data to guide the spatial propagation of well constraints and update the low-frequency background. The readable waveform information is then decoded under this background condition to construct an enhanced initial model. The following experiments evaluate the contributions of background updating, initial model enhancement, and physics-based inversion to establish the modeling value of these representations.

## 3.2 Synthetic-data experiments

The preceding analysis shows that DFD preserves waveform information under observation perturbations and supports structural estimates consistent with the baseline observations. We use the Overthrust model to examine whether these representation properties translate into improvements in impedance modeling. We first compare the effects of different structural information sources on low-frequency background updating. We then construct an enhanced initial model from the updated background and perform physics-based inversion under matched settings to assess the contributions of background updating, initial-model enhancement, and subsequent inversion.

### 3.2.1 Data and experimental setup

The experiments use an Overthrust impedance volume of $360 \times 360 \times 360$ samples with a temporal sampling interval of 1 ms. Reflection coefficients are calculated from impedance contrasts between adjacent samples and convolved with a zero-phase Ricker wavelet with a peak frequency of 30 Hz to generate the baseline seismic data. Five conditioning wells are specified within the model. Their impedance logs are low-pass filtered at 10 Hz and interpolated using inverse-distance weighting to construct the input low-frequency model $I_0$. This model provides a background reference under sparse well constraints, allowing us to assess how seismic structural information improves the representation of interwell impedance variations. Figure 5 shows the Overthrust impedance model, baseline seismic data, conditioning well locations, and input low-frequency model.

Zero-mean additive white Gaussian noise is added to the baseline seismic data at signal-to-noise ratios of 10 and 0 dB. The encoder, waveform readout head, and initial-model enhancement network remain fixed throughout testing.

NRMSE and PCC quantify impedance error and agreement in variation patterns, respectively. For background evaluation, both the estimated models and the ground truth are low-pass filtered at 10 Hz. The initial models and inversion results are evaluated against the full impedance ground truth.

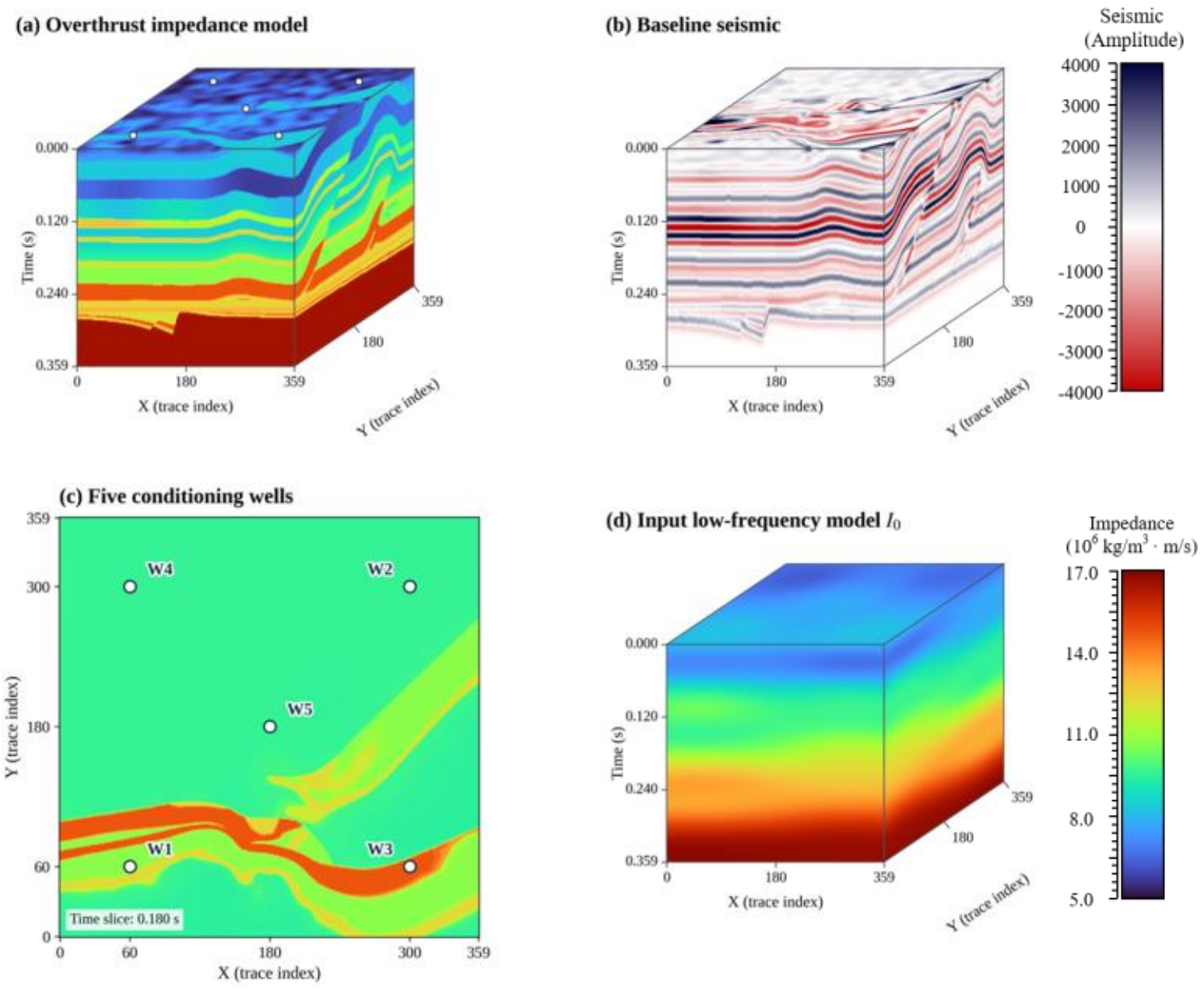

**Fig. 5.** Overthrust model and experimental setup. (a) Impedance model; (b) synthetic seismic data; (c) Conditioning well locations; (d) input low-frequency model $I_0$.

### 3.2.2 Structure-guided low-frequency background updating

To examine how the structural information retained by the representations supports background construction, we compare three sources of structural guidance: GST orientations estimated from the original seismic data, GST orientations estimated from DFD readout waveforms, and fusion of the two orientation estimates. All three approaches use the same GST parameters, input prior, well constraints, and background updating settings. By varying the source of structural information, we assess how observed and representation-derived structures influence interwell background updating. Table 5 summarizes the quantitative results. Figure 6 compares the ideal and input low-frequency models with the updated backgrounds under baseline conditions and shows how the background errors vary with noise level.

**Table 5.** Low-frequency background evaluation using different sources of structural guidance (NRMSE / PCC).

| Method | Baseline | 10 dB | 0 dB |
| --- | --- | --- | --- |
| Input low-frequency model | 6.010 / 0.9598 | 6.010 / 0.9598 | 6.010 / 0.9598 |
| Original seismic GST | **5.496 / 0.9668** | 5.905 / 0.9628 | 7.622 / 0.9412 |
| DFD readout GST | 5.801 / 0.9636 | 5.655 / 0.9651 | 5.747 / 0.9638 |
| Direction fusion | 5.615 / 0.9655 | **5.588 / 0.9659** | **5.746 / 0.9639** |

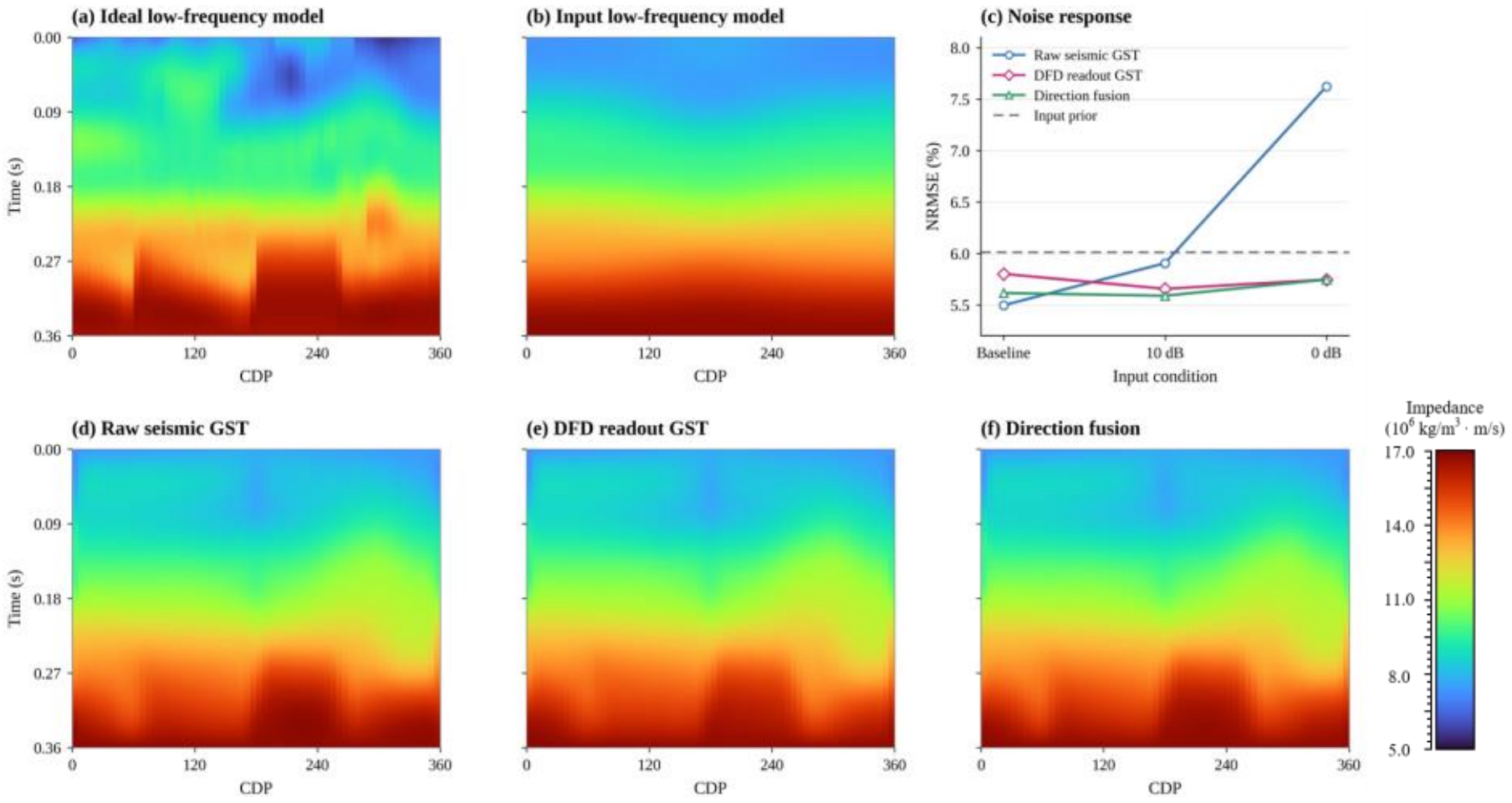

**Fig. 6.** Structure-guided low-frequency background updating on Overthrust. (a) Ideal low-frequency model; (b) input low-frequency model; (c) NRMSE under different noise conditions; (d)-(f) baseline results using original seismic GST, DFD readout GST, and direction fusion, respectively.

Under baseline conditions, GST from the original seismic data yields the lowest error, reducing NRMSE from 6.010% for the input prior to 5.496%. This result indicates that the observed reflection structure provides useful constraints on the interwell background distribution. As noise increases, however, its background estimates deteriorate: at 0 dB, NRMSE reaches 7.622%, exceeding that of the input prior. In contrast, GST from DFD readout waveforms maintains NRMSE between 5.655% and 5.801% across the three conditions, consistently outperforming the input prior. The waveform and structural preservation observed in the preceding section thus translate into improvements in low-frequency background construction.

Direction fusion combines the contributions of the two structural sources. Under baseline and 10 dB conditions, it outperforms the approach using only the readout waveforms. At 10 dB, fusion achieves the lowest NRMSE, with a 5.36% reduction relative to the original seismic GST. At 0 dB, its performance is close to that of the readout-only approach, while reducing NRMSE by 24.62% relative to the original seismic GST and increasing PCC from 0.9412 to 0.9639. It also improves on the input prior, reducing NRMSE from 6.010% to 5.746%. These results show that representation-derived structure provides useful supplementary constraints when observation quality declines, allowing background updating to retain an improvement over the input prior.

The results support combining structural information from the original seismic data and representation readout for background construction. The original seismic data provide effective geometric constraints under baseline conditions, whereas the readout-derived structure improves the stability of background updating under perturbations. Well logs and the input prior provide the impedance background reference, while the two structural sources jointly constrain interwell variations, yielding the representation-guided low-frequency model $I_b$ for subsequent initial-model enhancement.

### 3.2.3 Initial-model enhancement and physics-based inversion

Seismic representations are further used to enhance the initial model based on the background obtained through direction fusion. The updated background $I_b$ and corresponding seismic data are passed through the initial-model enhancement network with its parameters fixed. Representation decoding conditioned on the low-frequency background supplements impedance variations inadequately captured by the background, and the full network output is taken as the enhanced initial model $I_e$. Comparisons among the input prior $I_0$, the representation-guided low-frequency model $I_b$, and the enhanced initial model $I_e$ distinguish the contributions of background updating and representation decoding to initial model construction.

Each model then serves as both the initialization and reference constraint for IRLS and ADMM inversion. Within each noise condition and inversion scheme, all comparisons use the same observed seismic data, wavelet, solver parameters, and iteration budget to examine whether initial-model improvements translate into gains in impedance inversion. Table 6 reports the errors and correlations before and after inversion, evaluated against the full impedance ground truth. Figure 7 presents the corresponding model and inversion sections, together with representative trace comparisons.

**Table 6.** Reference models and their inversion results (NRMSE / PCC)

| Data condition | Stage | $I_0$ | $I_b$ | $I_e$ |
| --- | --- | --- | --- | --- |
| Baseline | Before inversion | 12.016 / 0.8689 | 11.875 / 0.8735 | **7.587 / 0.9537** |
| | IRLS | 8.404 / 0.9397 | 8.189 / 0.9454 | **6.593 / 0.9648** |
| | ADMM | 9.826 / 0.9163 | 9.642 / 0.9223 | **6.966 / 0.9613** |
| 10 dB | Before inversion | 12.016 / 0.8689 | 11.857 / 0.8738 | **7.707 / 0.9516** |
| | IRLS | 8.443 / 0.9390 | 8.211 / 0.9448 | **6.697 / 0.9632** |
| | ADMM | 9.834 / 0.9161 | 9.630 / 0.9223 | **7.049 / 0.9599** |
| 0 dB | Before inversion | 12.016 / 0.8689 | 11.955 / 0.8714 | **9.543 / 0.9241** |
| | IRLS | 8.790 / 0.9328 | 8.708 / 0.9359 | **7.910 / 0.9477** |
| | ADMM | 9.898 / 0.9148 | 9.817 / 0.9185 | **8.367 / 0.9433** |

The initial-model enhancement network improves the reference model before physics-based inversion. Under baseline conditions, NRMSE decreases from 11.875% for $I_b$ to 7.587% for $I_e$, while PCC increases from 0.8735 to 0.9537. Relative to the input prior, the enhanced initial model reduces the error by 36.86%. At 10 dB, $I_e$ achieves an NRMSE of 7.707%, close to its baseline accuracy. At 0 dB, enhancement reduces the error from 11.955% for the updated background to 9.543%, which remains 20.58% below that of the input prior. Together with the low-frequency evaluation in the preceding section, these results distinguish the roles of the two stages: structural guidance improves the background trend, while representation decoding conditioned on that background supplements unresolved impedance variations, providing a more accurate reference for subsequent inversion.

The enhanced initial model also improves both inversion schemes. Under baseline conditions, IRLS yields NRMSE values of 8.189% and 6.593% using $I_b$ and $I_e$, respectively; the corresponding ADMM values are 9.642% and 6.966%. The improvements from initial-model enhancement are therefore retained after inversion. Relative to the inversion results obtained using $I_0$, using $I_e$ reduces IRLS and ADMM NRMSE by 21.55% and 29.11% under baseline conditions, 20.68% and 28.32% at 10 dB, and 10.02% and 15.47% at 0 dB, respectively. PCC also increases in each comparison.

Physics-based inversion further improves impedance recovery from the enhanced initial model. Under baseline conditions, the NRMSE of $I_e$ decreases from 7.587% before inversion to 6.593% after IRLS and 6.966% after ADMM, with the same improvement trend observed under both noise conditions. Representation-assisted enhancement thus improves the initial model before inversion, while subsequent inversion combines the observed seismic data with the reference-model constraint to further improve impedance recovery.

The Overthrust experiments show that DFD representations support initial model construction through structural guidance and model enhancement. Their information retention under perturbations provides a stable structural basis for interwell background updating, while representation decoding conditioned on the low-frequency background supplements impedance variations inadequately captured by that background. The resulting enhanced initial models improve both sparsity-constrained inversion schemes across the tested noise conditions, demonstrating the value of seismic representations for impedance inversion through improved initial model construction.

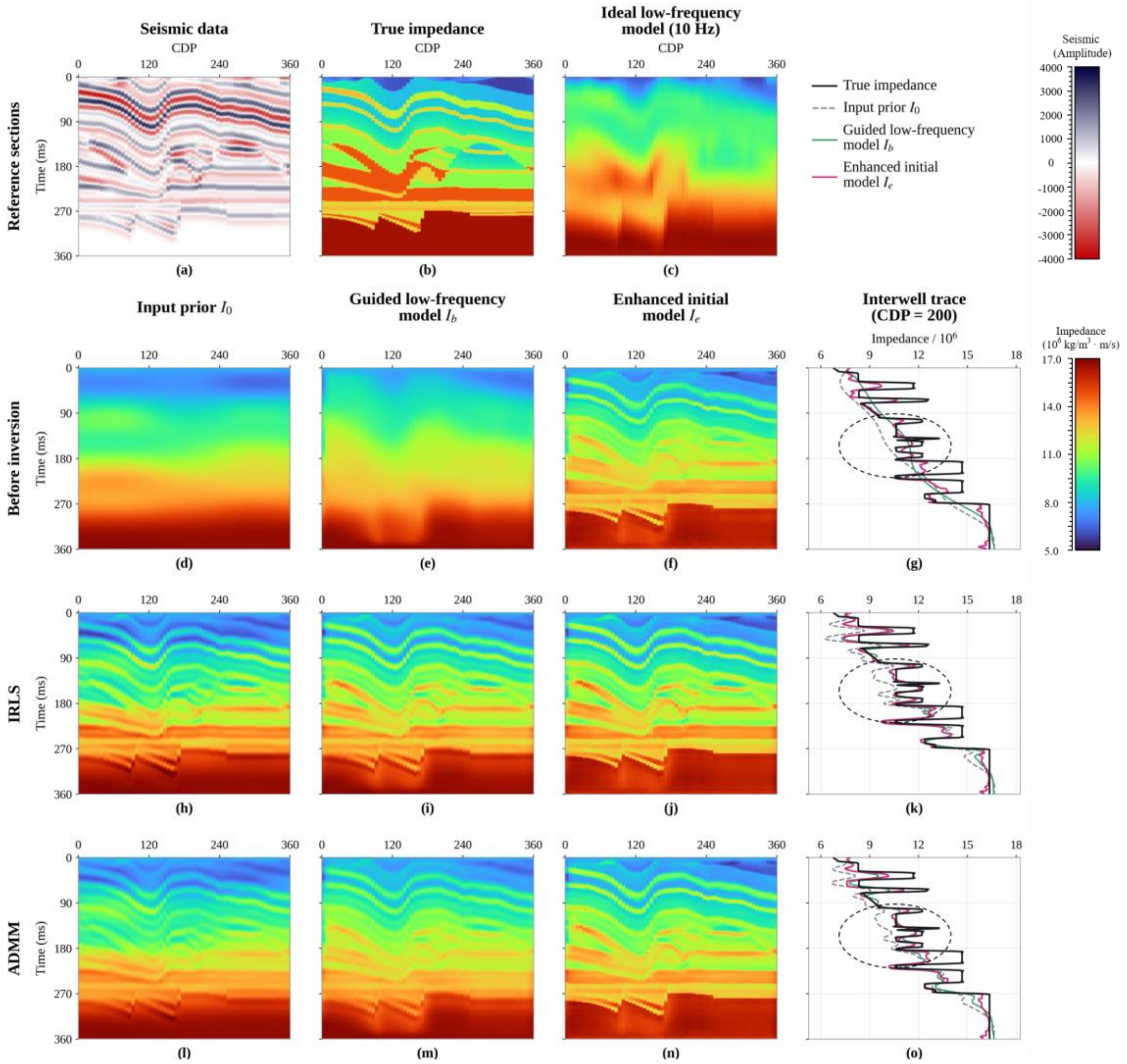

Fig. 7. Initial models and inversion results on Overthrust under baseline conditions. (a)-(c) Seismic data, true impedance, and ideal low-frequency model; (d)-(f) $I_0$, $I_b$, and $I_e$ before inversion; (h)-(j) corresponding IRLS results; (l)-(n) corresponding ADMM results; (g), (k), (o) Trace comparisons before inversion and after IRLS and ADMM, respectively.

## 3.3 Field-data experiments

This section examines the inversion value of seismic representations under field acquisition conditions and limited well constraints. Comparisons among the input low-frequency model, the representation-guided low-frequency model, and the enhanced initial model assess the contributions of structural relationships and waveform information to model construction, followed by their application in the two physics-based inversion schemes.

### 3.3.1 Field data and evaluation setup

The seismic data were acquired from a field survey in China, with a temporal sampling interval of 1 ms and a processing window of approximately 0.8-1.2 s. Eight wells are available in the survey area. Five conditioning wells are used to construct the input low-frequency model through interpolation guided by interpreted horizons, while the remaining three wells are reserved for independent evaluation. Figure 8 shows a representative seismic section and the input low-frequency model.

All comparisons use the same observed seismic data, a common average wavelet, and the same well-to-seismic ties. Low-frequency models are evaluated against well-log impedance low-pass filtered at 10 Hz. Enhanced initial models and inversion results are compared with well-log impedance filtered to a bandwidth consistent with the seismic data. The pretrained encoder and initial-model enhancement network remain fixed.

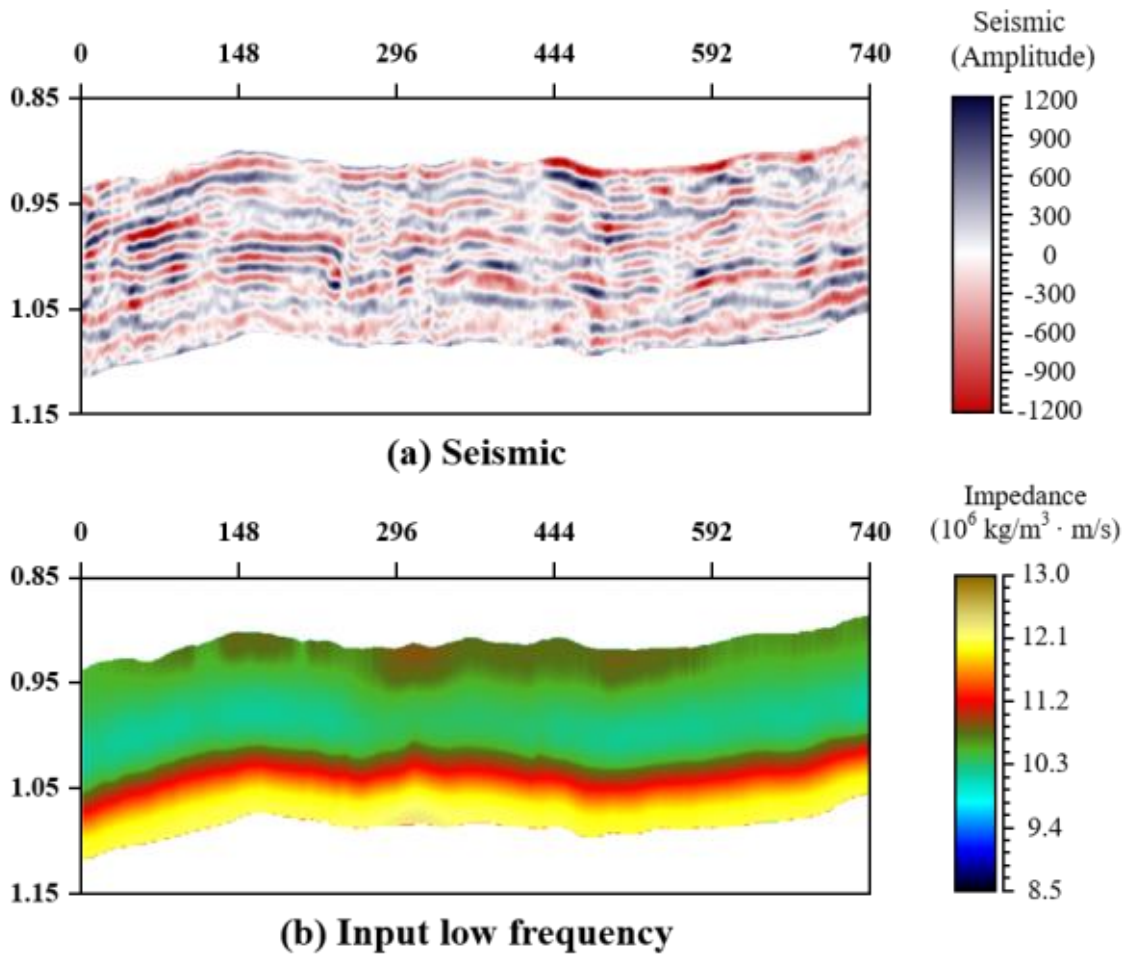

**Fig. 8.** Representative seismic section and input low-frequency for the field survey.

### 3.3.2 Representation-guided low-frequency model construction and initial-model enhancement

Under the conditioning well constraints, structural information extracted from the seismic data and DFD representations guides the spatial propagation of low-frequency impedance information. The input low-frequency model is thereby updated to obtain the representation-guided low-frequency model $I_b$. Well logs provide the impedance background reference, while structural information establishes spatial constraints between wells. Together, they constrain the background trend and lateral variations, providing a basis for subsequent initial-model enhancement. Table 7 compares the low-frequency models at the three evaluation wells.

**Table 7**. Comparison of low-frequency models at the field evaluation wells (NRMSE / PCC).

| Evaluation well | $I_0$ | $I_b$ |
| --- | --- | --- |
| Well 1 | 4.185 / 0.9813 | **2.242 / 0.9958** |
| Well 2 | 4.369 / 0.9510 | **3.294 / 0.9916** |
| Well 3 | 2.570 / 0.9414 | **1.828 / 0.9622** |
| Average | 3.708 / 0.9579 | **2.455 / 0.9832** |

The representation-guided low-frequency model yields lower errors than the input model at all three evaluation wells. Mean NRMSE decreases from 3.708% to 2.455%, a relative reduction of 33.79%, while mean PCC increases from 0.9579 to 0.9832. These results show that, with well logs providing the background reference, representation-guided interwell updating improves both impedance levels and trends at the evaluation wells, providing a more accurate low-frequency basis for initial-model enhancement.

The updated model $I_b$ and corresponding seismic data are then passed through the fixed initial-model enhancement network. Representation decoding conditioned on the low-frequency background supplements local impedance variations to construct the enhanced initial model $I_e$.

When evaluated against well-log impedance, initial-model enhancement reduces the three-well mean NRMSE from 5.044% for $I_b$ to 3.988% for $I_e$, a relative reduction of 20.94%, and increases PCC from 0.8649 to 0.9337. Both error and curve-shape agreement improve at all three wells. At Well 3, NRMSE decreases from 5.272% to 3.729%, while PCC increases from 0.7783 to 0.9013. These improvements are achieved before physics-based inversion, showing that representation decoding supplements the low-frequency model with useful information about impedance variations.

Low-frequency model updating and initial-model enhancement thus make complementary contributions. The former improves background trends through the propagation of well constraints, while the latter uses waveform information encoded in the representations to better capture local variations. Together, they provide a more informative reference model for subsequent inversion.

### 3.3.3 Inversion results

IRLS and ADMM inversions are performed using $I_0$, $I_b$, and $I_e$ as both the initialization and reference constraint. Within each inversion scheme, all comparisons use the same observed seismic data, wavelet, solver parameters, and iteration budget, with six IRLS iterations and 200 ADMM iterations. Table 8 reports the results at each well before and after inversion, distinguishing improvements in model construction from their retention during physics-based inversion.

**Table 8.** Initial models and inversion results at the field evaluation wells (NRMSE / PCC)**.**

| Well | Stage | $I_0$ | $I_b$ | $I_e$ |
| --- | --- | --- | --- | --- |
| Well 1 | Before inversion | 6.260 / 0.8752 | 4.622 / 0.9111 | **3.696 / 0.9573** |
| | IRLS | 5.935 / 0.8749 | **4.080 / 0.9401** | 4.200 / 0.9318 |
| | ADMM | 5.763 / 0.9161 | 3.800 / 0.9573 | **3.638 / 0.9590** |
| Well 2 | Before inversion | 5.830 / 0.8776 | 5.237 / 0.9055 | **4.538 / 0.9424** |
| | IRLS | 5.263 / 0.9217 | 4.081 / 0.9669 | **3.975 / 0.9699** |
| | ADMM | 5.389 / 0.9168 | 4.499 / 0.9462 | **4.156 / 0.9609** |
| Well 3 | Before inversion | 5.431 / 0.7902 | 5.272 / 0.7783 | **3.729 / 0.9013** |
| | IRLS | 3.958 / 0.9060 | 3.099 / **0.9450** | **3.040** / 0.9397 |
| | ADMM | 4.169 / 0.9080 | 3.694 / 0.9129 | **3.130 / 0.9352** |
| Average | Before inversion | 5.841 / 0.8477 | 5.044 / 0.8649 | **3.988 / 0.9337** |
| | IRLS | 5.052 / 0.9009 | 3.753 / **0.9507** | **3.738** / 0.9471 |
| | ADMM | 5.107 / 0.9136 | 3.998 / 0.9388 | **3.641 / 0.9517** |

The overall gains from initial-model enhancement are retained in both inversion schemes. Relative to the results obtained using the input low-frequency model, using $I_e$ reduces mean NRMSE from 5.052% to 3.738% for IRLS and from 5.107% to 3.641% for ADMM, corresponding to relative reductions of 26.01% and 28.70%, respectively. Mean PCC increases to 0.9471 and 0.9517. Both schemes yield lower NRMSE and higher PCC at all three evaluation wells than their $I_0$-based counterparts, indicating that the enhanced initial model provides effective constraints for field-data inversion.

Comparisons between $I_b$ and $I_e$ distinguish the contributions of low-frequency model improvement and supplementary local variations. The representation-guided low-frequency model already improves both inversion schemes. ADMM retains additional gains from initial-model enhancement, with lower errors and higher correlations at all three wells than the results obtained using $I_b$. Mean NRMSE decreases from 3.998% to 3.641%, a further reduction of 8.92%, while PCC increases from 0.9388 to 0.9517. These results show that the local variations supplied by representation decoding contribute to impedance recovery under the observed seismic constraints.

The two inversion schemes respond differently to initial-model enhancement. For IRLS, replacing $I_b$ with $I_e$ further reduces mean NRMSE by 0.40%, while mean PCC decreases from 0.9507 to 0.9471. Thus, the additional reduction in mean error is smaller for IRLS, whereas ADMM retains a more pronounced benefit from initial-model enhancement.

Figure 9 compares the low-frequency models, initial models, and inversion results at the held-out wells. Figures 10 and 11 show the impedance sections obtained with IRLS and ADMM, respectively, using the three reference models.

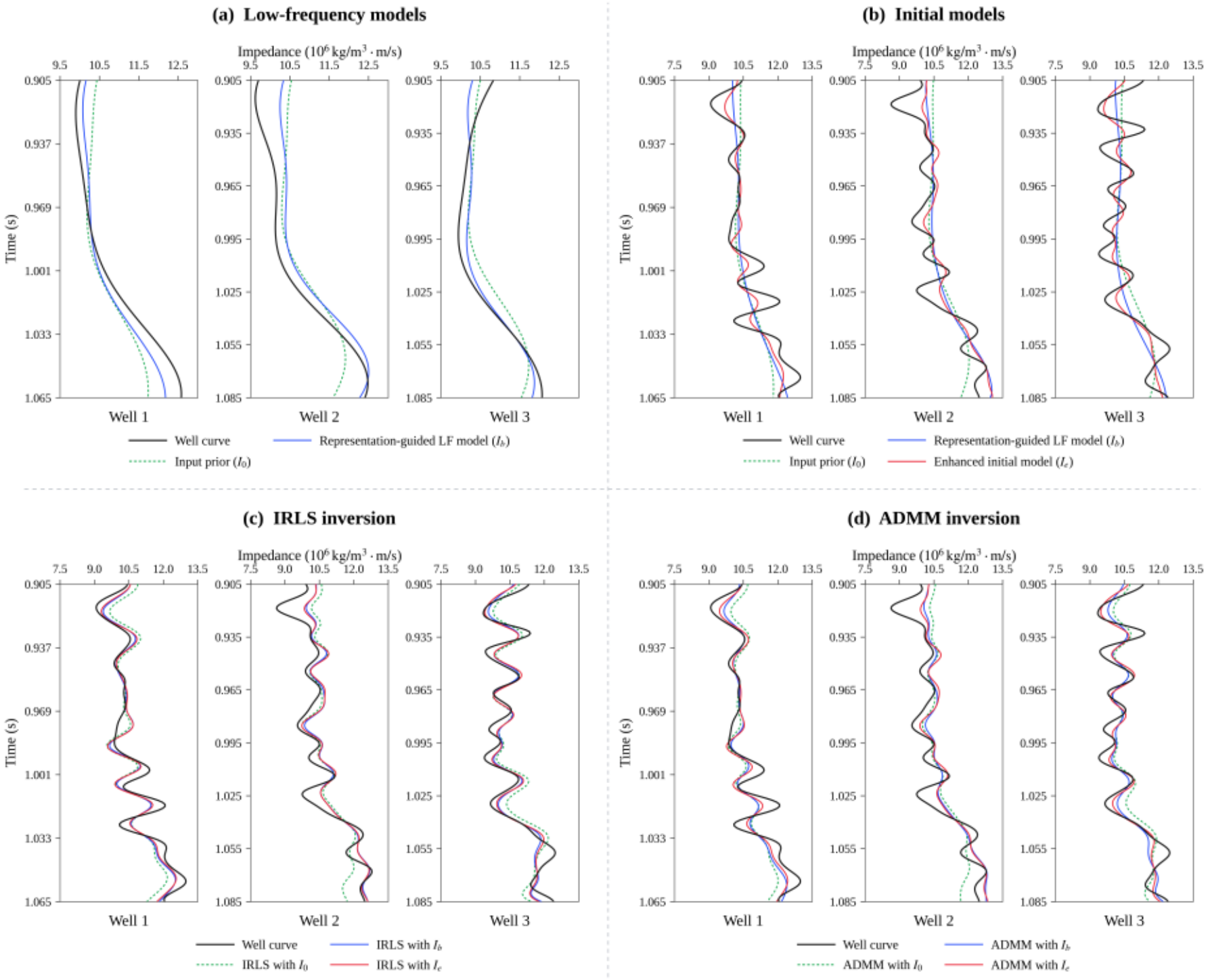

**Fig. 9.** Low-frequency models, initial models, and inversion results at the field

evaluation wells. (a) Input and representation-guided low-frequency models; (b) initial models before and after enhancement; (c) IRLS results using different reference models; (d) corresponding ADMM results.

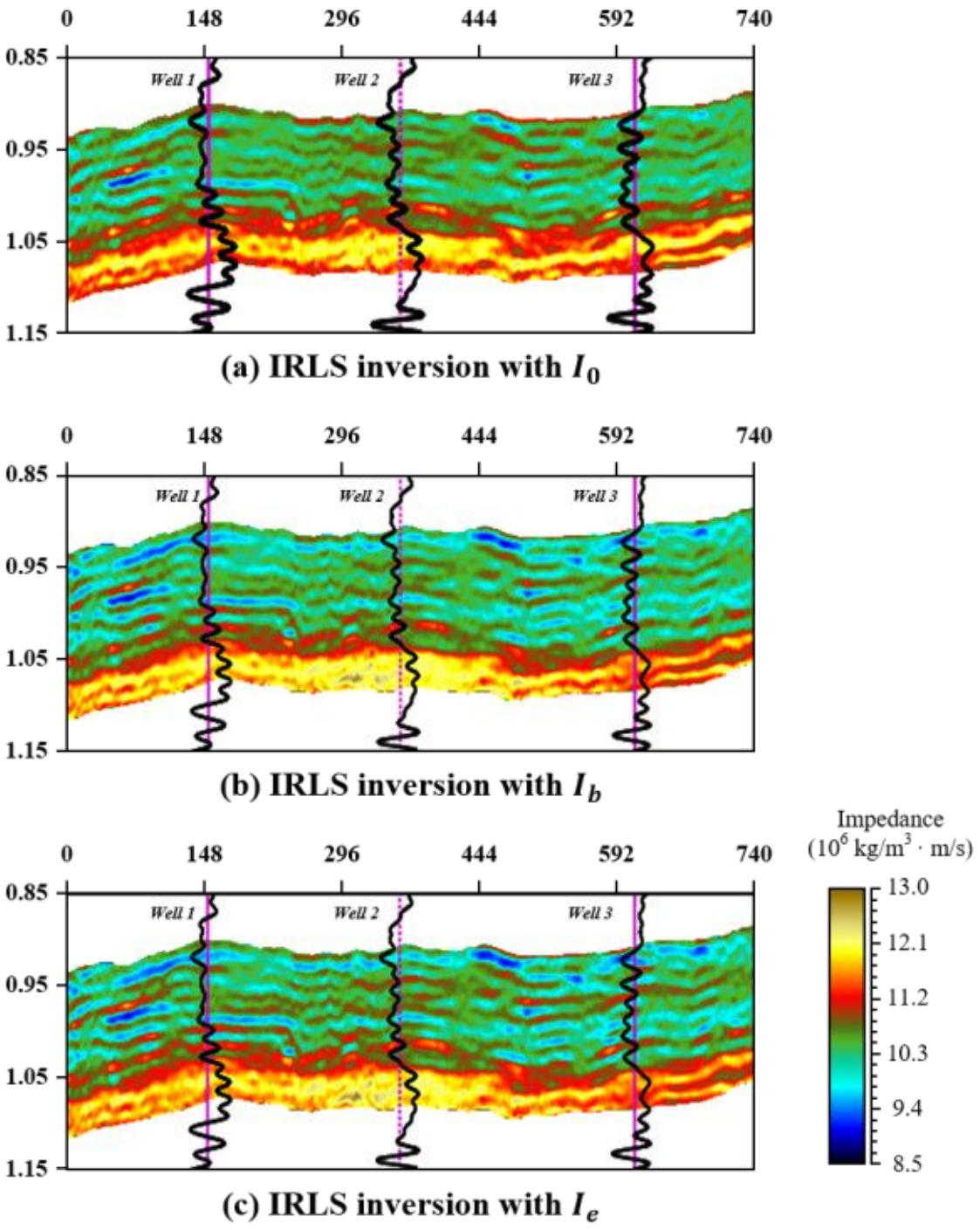

**Fig. 10.** IRLS inversion results for the field data. (a)-(c) Results using $I_0$, $I_b$, and $I_e$ as reference models, respectively.

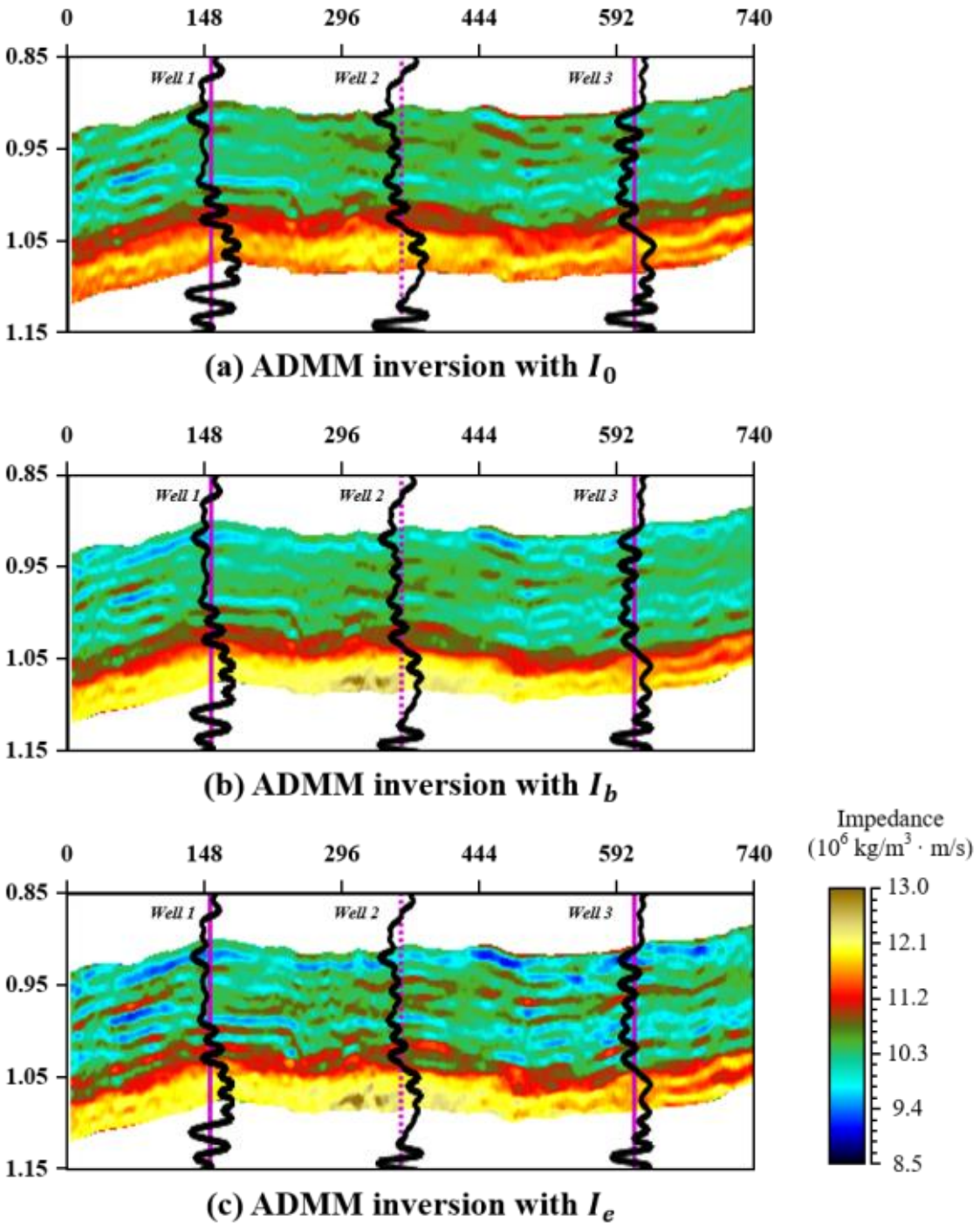

**Fig. 11.** ADMM inversion results for the field data. (a)-(c) Results using $I_0$, $I_b$, and $I_e$

as reference models, respectively.

The field results show that seismic representations support initial model construction through structural relationships and waveform information. Structural relationships guide low-frequency model updating under well constraints, while waveform information improves the model’s description of local impedance variations. The resulting enhanced initial model improves both physics-based inversion schemes relative to the corresponding results obtained using the input low-frequency model, translating representation information into gains in field-data impedance inversion.

# 4 Discussion

## 4.1 Information retention under perturbations and its value for structural modeling

The modeling value of seismic representations depends on what information can be read out and how well that information is retained under observation perturbations. All four representations exhibit high baseline readout correlations, whereas DFD better preserves complex-frequency and waveform information under added noise and supports more consistent structural orientation estimates. With the encoders and readout heads fixed during evaluation, the observed information retention is reflected in waveform and structural estimates through an established mapping. For low-frequency modeling, it provides a more stable basis for estimating interwell correspondences, linking latent-space analysis to the spatial constraints needed for the propagation of well constraints.

The complementary behavior of the original seismic data and representation readout further clarifies how this information can be used. On Overthrust, GST from the original seismic data yields the lowest low-frequency model error under baseline conditions, while DFD readout waveforms provide more stable structural orientations with added noise. These results support combining the structural detail available in direct observations with the information-retention capability of the representations. The fused model outperforms the input prior under baseline and both added-noise conditions (Table 5), showing that their joint use translates representation stability into practical gains in interwell background construction.

## 4.2 Complementary roles of well constraints and seismic representations in initial model construction

Low-frequency model construction requires both an impedance reference and a description of its spatial distribution. Well logs provide local impedance constraints, the existing model supplies the background trend, and structural relationships determine how this information is propagated between wells. Structure-guided regularization has used reflection geometry to organize model constraints and extend local well information into interwell regions (Wu, 2017). Here, pretrained representations provide a source of structural information, allowing information that remains readable under perturbations to contribute to spatial correspondence estimation. Background improvement thus reflects adjustments to the spatial distribution jointly constrained by well logs, the existing model, and representation-derived structure.

Decoding conditioned on this low-frequency background converts waveform information in the representations into local impedance variations in the initial model. Background models and seismic data have been supplied jointly as network inputs for inversion with prior-model constraints (Zhang et al., 2021). We construct initial models from frozen representations and guide conditional decoding through a differentiable physics-based solver, linking model learning to subsequent inversion. The background supplies the impedance reference, while representation decoding supplements local variations. Improvements in low-frequency trends and target-band impedance at the evaluation wells support these complementary roles (Table 7 and Table 8). Structural guidance and conditional decoding thus form two connected ways of using representation information to improve the inversion reference model.

## 4.3 Role of enhanced initial models in physics-based inversion

The enhanced initial model contributes to physics-based inversion through the iterative starting point, the absolute impedance scale, and a reference constraint maintained throughout the solution process. This allows the well-constrained background and representation-derived local variations to influence the inversion throughout its iterations. IRLS follows the differentiable solution process used during training, while ADMM uses the enhanced reference under a different sparse regularization objective. Their improvements over the corresponding inversions using the input low-frequency model, on both synthetic and field data (Table 6 and Table 8), show that initial models can carry representation-assisted modeling information into acoustic impedance recovery under different sparsity constraints.

The gains from background updating and supplementary local variations depend on the inversion scheme. Under the field experiment settings, most of the IRLS error reduction comes from the representation-guided low-frequency model, with only a small additional change in mean error after initial-model enhancement. ADMM retains a larger additional benefit. Both schemes balance seismic data fitting, reference-model constraints, and reflectivity sparsity under different objectives and solver settings. The additional benefit of local-variation enhancement therefore depends on how the supplied model information interacts with the inversion objective and solution process.

# 5 Conclusions

All four self-supervised seismic representations exhibit high decodability of frequency and waveform information under baseline conditions, with DFD showing an additional advantage in retaining this information under observation perturbations. Under additive white Gaussian noise, its complex-frequency and waveform readouts maintain high correlations with the baseline targets and support stable structural orientation estimates. Information retention in latent representations can therefore support structural modeling through waveform readout, providing useful geometric relationships for propagating low-frequency well constraints between wells.

Well constraints and seismic representations play complementary roles in initial model construction. Well logs and existing models provide the impedance background reference, structural relationships guide the spatial propagation of low-frequency information, and decoding conditioned on the low-frequency background supplements local impedance variations. Across the three field evaluation wells, mean low-frequency NRMSE decreases by 33.79% relative to the input low-frequency model. Initial-model enhancement further improves target-band impedance accuracy and agreement in curve shape. Background updating and supplementary local variations jointly improve the inversion reference, demonstrating how representation information contributes to different model components.

Initial models provide an effective link between seismic representations and the constraints used in physics-based inversion. On Overthrust, the enhanced initial model improves both IRLS and ADMM results under baseline and both added-noise conditions. For the field data, mean NRMSE decreases by 26.01% and 28.70% for IRLS and ADMM, respectively, relative to the corresponding results obtained using the input low-frequency model. Background and local-variation information obtained through representation-assisted modeling thus contribute to impedance recovery through initialization and reference constraints maintained throughout inversion, translating initial-model improvements into gains under different sparsity constraints.

## Acknowledgments

The authors cordially thank the sponsorship of the National Natural Science Foundation of China (42621002).